\documentclass[12pt,letterpaper]{article}
\usepackage[margin=1.15in]{geometry}
\usepackage[numbers,sort&compress]{natbib}

\usepackage[T1]{fontenc}
\usepackage{lmodern}
\usepackage{amsmath,amssymb}
\usepackage{booktabs,tabularx,array}
\usepackage{graphicx}
\usepackage{xcolor}
\usepackage[section]{placeins}
\usepackage[colorlinks=true,linkcolor=blue,citecolor=blue,urlcolor=blue]{hyperref}

\graphicspath{{paper_2x3_grids/}}
\newcolumntype{Y}{>{\raggedright\arraybackslash}X}
\newcommand{\unit}[1]{\ensuremath{\,\mathrm{#1}}}
\begin{document}

\title{Global Electricity, Water and Carbon Footprints of Data Center Expansion: Scenario-Based Projections and Uncertainty Analysis for 2026--2035}

\author{Bishal Sarker\textsuperscript{*}, Md Niamul Islam Sium, and Asma Ul Hosna\\[0.4em]
\small The University of Texas at El Paso\\[0.5em]
\small \textsuperscript{*}Corresponding author\quad
\href{mailto:bsarker3@miners.utep.edu}{bsarker3@miners.utep.edu}\\[0.2em]
\small Md Niamul Islam Sium\quad
\href{mailto:msium@miners.utep.edu}{msium@miners.utep.edu}\\[0.2em]
\small Asma Ul Hosna\quad
\href{mailto:masmaulhosna@miners.utep.edu}{nasmaulhosna@miners.utep.edu}}
\date{}
\hypersetup{pdfauthor={Bishal Sarker; Md Niamul Islam Sium; Asma Ul Hosna},
  pdftitle={Global Electricity, Water and Carbon Footprints of Data Center Expansion}}
\maketitle

\begin{abstract}
We develop a global scenario model of data-center electricity use, water consumption, greenhouse-gas emissions and water-stress exposure from 2026 to 2035. The model crosses four infrastructure scenarios with three AI adoption paths, using an assumed demand elasticity to adjust reference capacity. We quantify conditional uncertainty with Monte Carlo simulation and evaluate model inputs through one-at-a-time sensitivity analysis. Across the twelve scenarios, deterministic 2035 estimates range from 218 to 451 GW of installed capacity, 0.89 to 2.37 PWh of annual facility electricity use, 1.75 to 15.0 trillion litres of annual water consumption and 370 to 1,286 Mt CO$_2$e of annual greenhouse-gas emissions. In the deterministic matched-demand comparison under linear adoption, mitigation reduces annual greenhouse-gas emissions by about 25\%, water-stressed site equivalents by 24\% and total water consumption by 4\%. The modest water saving reflects the large modeled contribution of electricity generation to water consumption. The projections cover the entire data-center sector.
\end{abstract}

\noindent\textbf{Keywords.} 
Data centers, Electricity demand, Water consumption, Greenhouse-gas emissions, Water stress, Scenario analysis, Monte Carlo simulation

\section{Introduction}

Data centers keep digital services, cloud computing and AI running. As they grow, investment in chips, buildings and power systems is also increasing sharply. In 2025, data centers around the world used 17\% more electricity than in 2024. For those focused on AI, the increase was 50\% \cite{iea2026}. The International Energy Agency (IEA) expects that the total use will climb from 485\unit{TWh} in 2025 to 950\unit{TWh} in 2030 \cite{iea2026}. In the United States (US), data centers used 176\unit{TWh} of electricity in 2023. By 2028, this figure could reach between 325 and 580\unit{TWh} \cite{lbnl}.

Electricity is only one part of the footprint. Data centers also need a huge amount of water, mainly for cooling. Water is also used to generate their electricity. About 25\% of 9,347 mapped data centers are located in areas with water scarcity for at least one month of the year \cite{rosa}. Carbon emissions are a further by-product of data centers.

Several studies have estimated the water and carbon footprints of data centers and AI. An early study estimated that data centers had a water footprint of anywhere from 767 to 147,810 million m$^3$ a year, based on 2010 energy use. That huge range shows how uncertain the numbers were \cite{ristic}. Another study estimated that training GPT-3 in U.S. data centers used about 5.4 million litres of water, including about 0.7 million litres on site. It also projected that AI around the world could withdraw 4.2--6.6 billion m$^3$ of water in 2027, and consume 0.38--0.60 billion m$^3$ of it \cite{li}. For AI servers in the United States, one team projected an annual water footprint of 731--1,125 million m$^3$ and additional carbon emissions of 24--44 Mt CO$_2$e a year between 2024 and 2030. They found that best practices could cut water footprints by up to 86\% and emissions by up to 73\% \cite{xiao}. More recently, a study estimated that AI systems could produce 32.6--79.7 Mt of CO$_2$ and have a water footprint of 312.5--764.6 billion litres in 2025. It also showed that company reports do not separate AI from other work \cite{devries}.

Existing studies differ in region, year and system boundary. So footprint estimates for AI, a single country or a single year cannot be directly compared with global totals for all data centers. There is a need for clear projections that look at electricity, direct and indirect water, carbon and water-stress exposure together. This study addresses these needs. It projects the footprint of all data centers from 2026 to 2035; it does not separate out the share caused by AI. It provides a combined global assessment that covers both direct and indirect water use, along with ranges based on probability. The study also compares mitigation options side by side under the same demand, tests how sensitive the results are and compares them with published estimates. These projections are conditional scenarios and should not be read as firm forecasts.

\section{Literature Review}

\subsection{Electricity demand, efficiency, and AI adoption}
Bottom-up studies try to explain how electricity is used in data centers. For this, they look at how much equipment there is and how heavily it is used. They also look at how efficient the hardware is and how much extra power the facility itself needs. Between 2010 and 2018, computing activity was increasing sharply. But the global data-center electricity use did not grow that much, as efficiency gains kept it in check \cite{masanet}. In the US, the demand for services and the electricity use were also decoupled \cite{shehabi2018}. However, this has changed. Recent US and global assessments show that electricity use is climbing again, as accelerated servers are being rolled out \cite{lbnl,iea2025,iea2026}.

These studies suggest that projections need to treat installed capacity, operating load and facility overhead separately. Also, past growth in electricity use alone cannot establish future demand with certainty.

An adoption curve alone also does not determine compute demand. Workload studies show why. Training and inference follow different demand patterns. Also, the energy needed for inference is not the same for every task and model \cite{iea2025,luccioni}. Even if the number of users stays exactly the same, electricity use can go in different directions. This depends on how often people use these tools, which models they pick and how much energy each task takes. In this study, the adoption paths show how far things move from a shared baseline for the sector. Their interpretation depends on what we assume about capacity share and demand elasticity.

\subsection{Water consumption and exposure to scarcity}
Comparing water footprints is difficult because facilities and reporting systems differ from one another \cite{ristic,mytton}. For direct cooling, the amount of water needed depends on the climate and how the cooling system is designed \cite{lei}. Indirect water use depends on where the electricity comes from and how the power plants are cooled \cite{macknick,siddik}. A fair comparison therefore requires studies to measure water against the same amount of electricity. They also need to keep withdrawals and consumption apart. Withdrawals mean the water that is taken from a source. On the other hand, consumption is the part that cannot be reused right away in the same system. For AI workloads, water estimates also depend on when and where the computing happens \cite{li}.

Water stress adds a further concern. In the US, data centers can face it in two places. One is the facility itself, and the other is the watersheds that supply their electricity \cite{siddik}. In this study, the baseline for facility exposure is partly based on global mapping \cite{rosa}. There is also the AWARE framework, which weighs water consumption by how much water is available \cite{boulay}. This matters because the same amount of water can mean very different things in watersheds with different levels of scarcity. It therefore makes sense to report direct and indirect water volumes separately. Also, stressed-site equivalents should only be treated as a screening measure. Simply counting the sites cannot tell us how much water is consumed in stressed basins. It also cannot tell us how water availability changes for other users.

\subsection{Emissions boundaries and mitigation}
Emissions are another important part of this picture. The estimated greenhouse-gas footprint of the information and communication technology sector depends on which services, equipment and lifecycle stages are counted \cite{freitag}. When it comes to individual workloads, it also matters when and where the electricity is used, as this affects operational emissions \cite{dodge}. Also, we cannot forget about the computing hardware, as its embodied emissions are important too \cite{wu}. In the US, this approach has been taken further for AI server deployment. Here, the researchers looked at how efficiency, electricity supply and siting affect the projected water and carbon footprints \cite{xiao}. At the global level, too little information is disclosed at the workload level. This makes it hard to estimate how much of the footprint is actually due to AI \cite{devries}. To compare these studies, their geography, year, workload coverage and lifecycle boundary all need to match.

This study builds on these works. For this, we use one shared global scenario framework from 2026 to 2035. This framework looks at electricity, direct and indirect water consumption and greenhouse-gas emissions. It also covers water-stress exposure. We also compare the mitigation options under matched demand. Here, the capacity and electricity trajectories are kept fixed. On the other hand, the environmental intensities and the assumed share of exposed sites are changed. In this way, we can see how the chosen mitigation assumptions affect each modeled outcome. This also clearly shows how much the water savings depend on the water consumed during electricity generation.

\section{Methodology}
\subsection{Adoption and demand-adjusted capacity}
Let $P_t$ denote population, $h_t$ the working-age share and $a_t$ the adoption fraction among eligible people. Then $U_t=P_th_ta_t$ is the number of AI users. Population inputs follow the Worldometers projection series \cite{worldometers}, which is based on the UN World Population Prospects \cite{unwpp}. The illustrative working-age share is 0.65 and initial adoption is 0.188; neither is treated as a fitted global estimate. The three adoption curves are linear ($a_t=a_0+0.012k$), exponential ($a_t=a_0e^{0.04k}$), and logistic ($a_t=0.60/[1+(0.60/a_0-1)e^{-0.20k}]$), where $a_0$ is initial adoption and $k=t-2026$. Rates are capped at one. The fixed reference user path is $U_t^*=0.65P_t\min(0.188+0.012k,1)$. The deterministic linear case coincides with this path. In Monte Carlo simulation and the initial-adoption sensitivity test, we vary the scenario value of $a_0$ while holding the reference path fixed.
\begin{equation}
 C_t^*=103\prod_{j=2026}^{t}(1+\gamma_j),\qquad
 C_t=C_t^*\left[(1-q)+q(U_t/U_t^*)^\beta\right].
\end{equation}
Here, $C_t^*$ is the reference capacity in GW, $\gamma_j$ is the capacity growth rate in year $j$ (Table~\ref{tab:scen}), $q$ is the AI reference share and $\beta$ is the demand elasticity. According to JLL, the capacity was 103 GW in 2025, and by the year 2030, it could reach about 200 GW \cite{jll}. In this study, we assume an AI reference share of $q=0.30$ and an elasticity of $\beta=1$. These values were not estimated by fitting any data. The reference growth already includes AI and cloud demand. So, the adjustment only shows how far things move away from that reference, and AI demand is not counted twice. For positive elasticity, capacity increases with the number of users. This follows from the model structure and is not empirical evidence of cause and effect.

The reported scenarios treat the JLL capacity anchors as facility-rated capacity. JLL labels the series as global data-center capacity \cite{jll}. The facility-rated interpretation is a modeling assumption. The number of capacity-equivalent facilities is $N_t=1000\,C_t/\bar m_t$, where $\bar m_t$ is the average facility size in MW. The same reference size is used in all scenarios: $\bar m_{2026}=1000(103)(1.14)/11000$ MW, growing by 5\% every year. Here, the facility counts are estimates based on capacity, not an actual census. The anchor figure of 11,000 is also approximate \cite{dcmap,voronoi}.

\subsection{Electricity and water}
For facility-rated capacity, $E_F=8.76\lambda C_t$, where $\lambda$ is the load factor, and $E_{IT}=E_F/\mathrm{PUE}$. For IT-rated capacity, $E_{IT}=8.76\lambda C_t$ and $E_F=\mathrm{PUE}E_{IT}$. PUE is assumed to be 1.4. We use an effective load factor of 0.54 for Mid. With 198 GW of reference capacity in 2030, this gives 938 TWh of facility electricity use, close to the IEA central projection of 950 TWh \cite{jll,iea2026}.

The direct water factor $\omega^{d}=0.38$ L/kWh is a facility-electricity-normalized proxy derived from approximately 66 billion litres divided by 176 TWh in the US \cite{lbnl}. Define $\omega^{d}_{IT}=\mathrm{PUE}\,\omega^{d}$. Then the direct water use is $W_d=E_{IT}\omega^{d}_{IT}=E_F\omega^{d}$ and the indirect water use is $W_i=E_F\omega^{i}$, in billion litres. The indirect factor $\omega^{i}=4.52$ L/kWh is US-specific \cite{lbnl}. Other factors are scenario proxies, not harmonized global estimates. The lower indirect factor 1.78 has a narrower generation boundary \cite{itif}.

\subsection{Emissions and exposure}
Electricity use also produces emissions. The operational CO$_2$e emissions can be calculated as $E_F I_t/1000$ Mt, where $I_t=458(1-\delta)^{t-2025}$ is the grid carbon intensity in g CO$_2$e/kWh \cite{ember} and $\delta$ is its annual rate of decline. Data center buildings and equipment also have their own embodied emissions. For this, we use $\varepsilon E_F 458(0.97)^{t-2025}/1000$ as an approximation, where $\varepsilon$ is the embodied ratio. This helps to test the sensitivity, but it is not a full lifecycle inventory. The CO$_2$-only fractions are also missing by default. So, the budget share and TCRE warming will not be reported until the matching CO$_2$ factors are available. To put this into context, the remaining budget from January 2026 is 130 Gt CO$_2$ for a 50\% chance of limiting the warming to 1.5 degrees Celsius \cite{forster}.

We calculate the water-stressed site equivalents as $N_ts_t$, where $s_t$ is the share of sites in water-stressed areas. Here, $s_t$ starts from 0.25 and is interpolated to a different endpoint for each scenario. The starting point is informed by previous work \cite{rosa}. But the future endpoints are only our assumptions, and not dated climate projections. Also, exposure alone cannot tell us that there is any local harm.

\section{Simulation design}
The four infrastructure scenarios retain the baseline growth, water, load and decarbonization settings (Table~\ref{tab:scen}); each is crossed with three adoption curves. Linear adoption is the reference for the primary four-way comparison. Mid and Mitigation share demand inputs and random draws. Monte Carlo simulation propagates input uncertainty using clipped normal and lognormal distributions (Table~\ref{tab:mc}). Intervals are conditional simulation quantiles, not confidence intervals. The script exports paired reductions, an alternative indirect-water case, one-at-a-time 20\% sensitivity tests, and robustness tests with half and 1.5 times the standard deviations and persistent growth shocks.
\begin{table}[htbp]
\centering\footnotesize
\setlength{\tabcolsep}{4pt}
\begin{tabular}{@{}lcccc@{}}
\toprule
Input & Low & Mid & Fast & Mitigation\\
\midrule
Capacity growth, 2026--2030 & 0.10 & 0.14 & 0.18 & 0.14\\
Capacity growth, 2031 & 0.08 & 0.11 & 0.15 & 0.11\\
Capacity growth, 2032 & 0.07 & 0.09 & 0.12 & 0.09\\
Capacity growth, 2033 & 0.06 & 0.08 & 0.10 & 0.08\\
Capacity growth, 2034 & 0.05 & 0.07 & 0.09 & 0.07\\
Capacity growth, 2035 & 0.05 & 0.06 & 0.08 & 0.06\\
Load factor $\lambda$ & 0.466 & 0.54 & 0.60 & 0.54\\
Direct facility water $\omega^{d}$ (L/kWh) & 0.19 & 0.38 & 1.80 & 0.19\\
Indirect water $\omega^{i}$ (L/kWh) & 1.78 & 4.52 & 4.52 & 4.52\\
Grid decline $\delta$ (per year) & 0.06 & 0.03 & 0.02 & 0.06\\
Stressed share in 2035 & 0.25 & 0.33 & 0.40 & 0.25\\
Embodied ratio $\varepsilon$ & 0.5 & 0.5 & 0.5 & 0.4\\
\bottomrule
\end{tabular}
\caption{Scenario settings. Growth rates for Low and Fast are assumptions.}
\label{tab:scen}
\end{table}

\begin{table}[htbp]
\centering\small
\begin{tabularx}{\textwidth}{@{}Y l c c@{}}
\toprule
Input & Distribution & SD or log-SD & Bounds\\
\midrule
Capacity growth, each year & Normal, independent & 0.02 & 0.01--0.35\\
Load factor & Normal & 0.04 & 0.35--0.75\\
Direct water factor & Log-normal & 0.35 & 0.05--3.00\\
Indirect water factor & Log-normal & 0.25 & 1.00--9.00\\
Grid decline & Normal & 0.01 & 0.005--0.12\\
Embodied ratio & Normal & 0.10 & 0.20--0.90\\
Stressed share in 2035 & Normal & 0.05 & 0.15--0.55\\
Initial adoption $a_0$ & Normal & 0.02 & 0.10--0.30\\
Demand elasticity $\beta$ & Normal & 0.20 & 0.50--1.50\\
AI reference share $q$ & Normal & 0.05 & 0.10--0.50\\
Facility-size growth & Normal & 0.02 & 0.00--0.10\\
PUE & Normal & 0.10 & 1.10--1.80\\
\bottomrule
\end{tabularx}
\caption{Monte Carlo input settings. Normal distributions use the scenario value as their mean, and log-normal distributions use it as their median. All standard deviations are assumptions. Draws are clipped at the bounds shown.}
\label{tab:mc}
\end{table}

\section{Results}
\subsection{Sector-wide trajectories and adoption effects}
\begin{figure}[p]\centering\includegraphics[width=\linewidth]{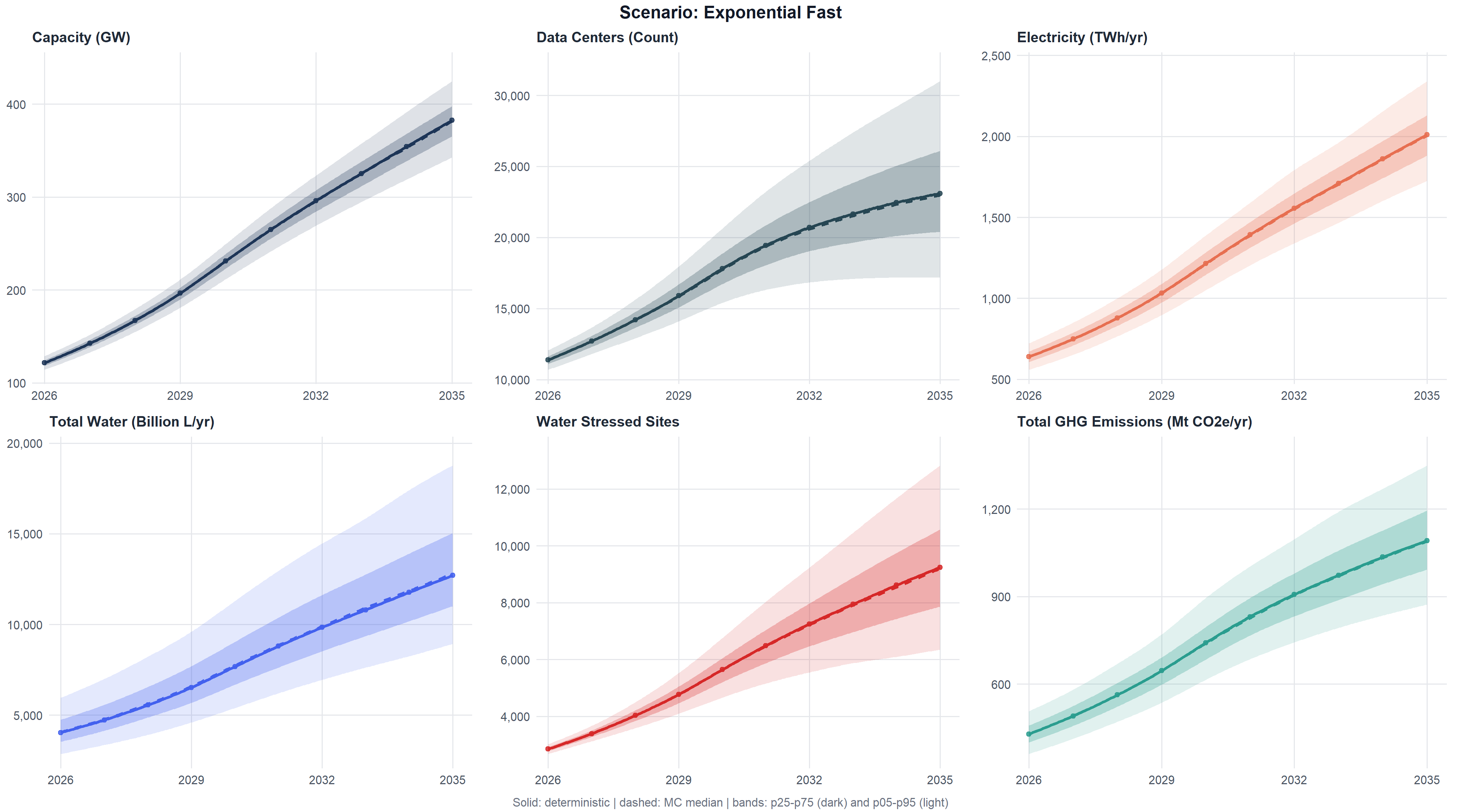}\caption{Exponential Fast scenario. Solid: deterministic; dashed: simulation median; bands: 25th--75th and 5th--95th percentiles.}\label{fig:expFast}\end{figure}

\begin{figure}[p]\centering\includegraphics[width=\linewidth]{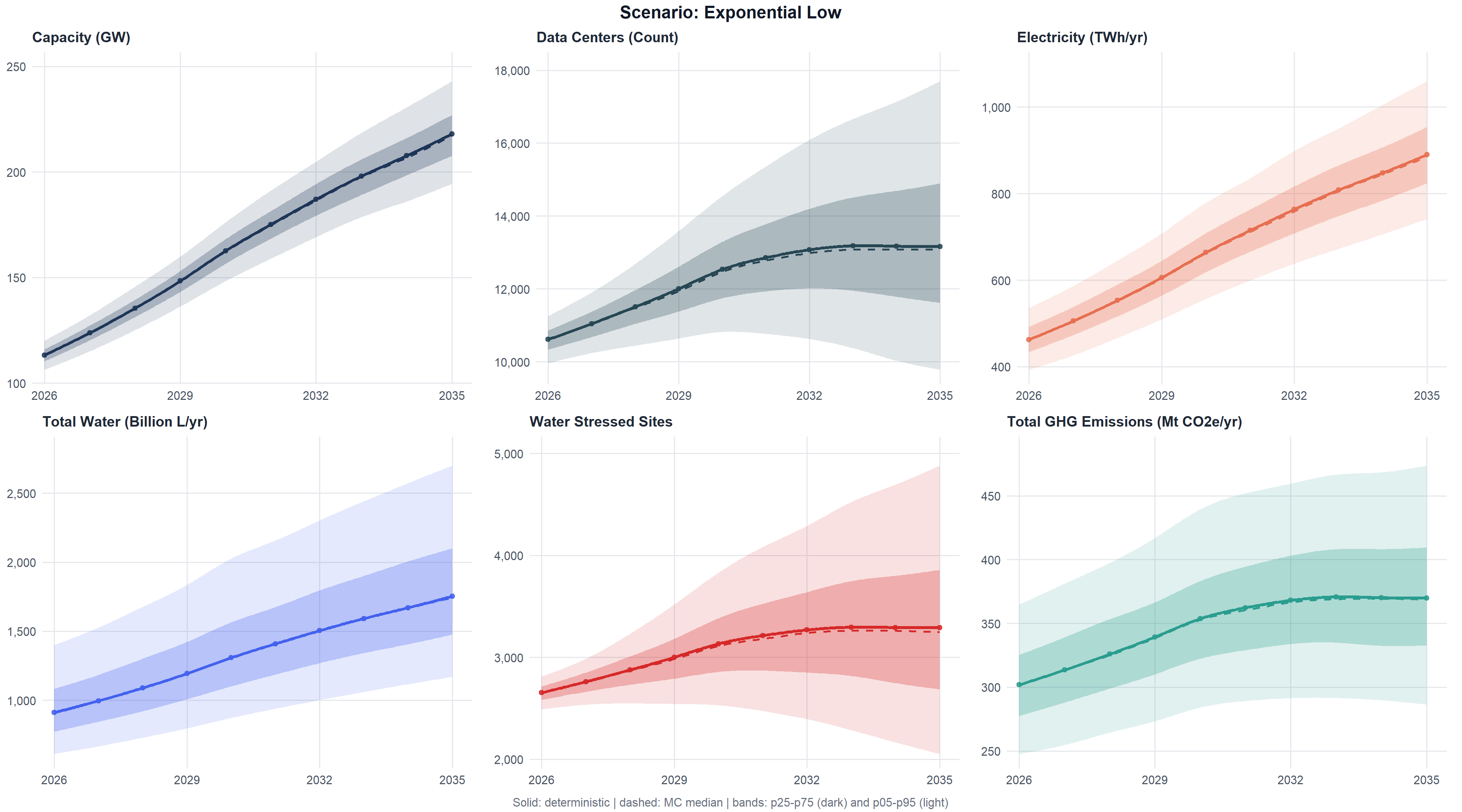}\caption{Exponential Low scenario. Solid: deterministic; dashed: simulation median; bands: 25th--75th and 5th--95th percentiles.}\label{fig:expLow}\end{figure}

\begin{figure}[p]\centering\includegraphics[width=\linewidth]{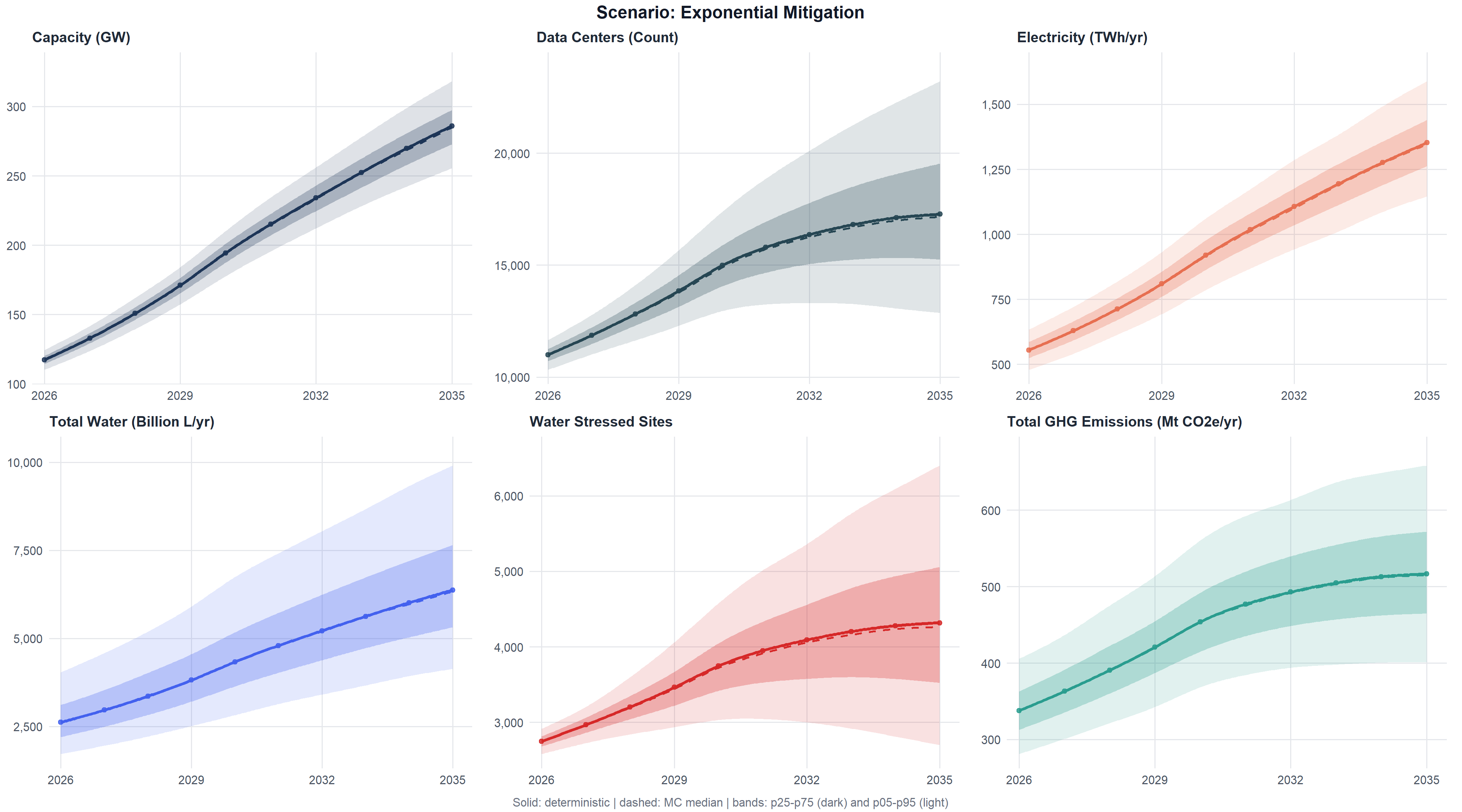}\caption{Exponential Mitigation scenario. Solid: deterministic; dashed: simulation median; bands: 25th--75th and 5th--95th percentiles.}\label{fig:expMit}\end{figure}

Figures~\ref{fig:expFast}--\ref{fig:expMit} show the exponential-adoption cases for the Fast, Low and Mitigation infrastructure scenarios. These cases are displayed in the main text because exponential adoption gives the lowest 2035 capacity of the three adoption paths in every infrastructure setting (Table~\ref{tab:results}), so the figures show the lower-demand end of the adoption range. Because the exponential path stays below the linear reference path after 2026, $U_t/U_t^*<1$ and the demand adjustment lowers capacity relative to the reference trajectory. In every infrastructure scenario, the 2035 capacity and electricity are 2.7\% lower than under linear adoption. The exponential Mid case and all linear and logistic cases are shown in Appendix~A. The primary four-way comparison and the headline matched-demand mitigation comparison use the linear reference path.


In the exponential Low case (Figure~\ref{fig:expLow}), capacity reaches 218 GW, electricity 890 TWh and total water 1,753 billion litres in 2035. Capacity-equivalent facilities and water-stressed site equivalents level off after 2033, at about 13,200 and 3,290. Total emissions peak at about 371 Mt CO$_2$e in 2033 and then stay near 370 Mt, because the cleaner grid offsets the growth in demand. In the exponential Fast case (Figure~\ref{fig:expFast}), capacity reaches 382 GW, electricity 2,010 TWh and water 12,704 billion litres. Emissions keep rising to 1,092 Mt CO$_2$e, and water-stressed site equivalents reach 9,238. Compared with Low, the Fast case has 1.75 times the capacity, 2.26 times the electricity, 7.2 times the water and 2.8 times the water-stressed site equivalents. The exponential Mitigation case (Figure~\ref{fig:expMit}) has the same capacity and electricity as the exponential Mid case (286 GW and 1,353 TWh). Its total water is 3.9\% lower (6,372 against 6,629 billion litres), its water-stressed site equivalents are 24.2\% lower (4,318 against 5,700), and its total emissions are 24.6\% lower (517 against 685 Mt CO$_2$e). Emissions in the Mitigation case flatten towards 2035, rising from 505 Mt CO$_2$e in 2033 to 517 Mt CO$_2$e in 2035.

In the scenario graphs, Data Centers (Count) denotes capacity-equivalent facilities, and Water Stressed Sites denotes water-stressed site equivalents. Table~\ref{tab:results} shows the deterministic 2035 endpoints from the model output, rounded for presentation. The simulated trajectories and conditional uncertainty bands can also be seen in the twelve scenario figures (Figures~\ref{fig:expFast}--\ref{fig:expMit} and Appendix~A). Across all infrastructure settings, logistic adoption gives the largest capacity in 2035. Linear adoption comes next, followed by exponential adoption. This order follows from the adoption rates we specified. It does not mean that these functional forms will always behave this way. Adoption changes the scale of the outcomes but not their ordering across infrastructure scenarios. At the start, the eligible population is about 5.40 billion, and about 1.01 billion of them are AI users. By the year 2035, the number of users could reach about 1.71 billion for the linear path and 1.56 billion for the exponential path. For the logistic path, this figure is even higher, at about 2.54 billion.
\begin{table}[htbp]\centering\scriptsize\setlength{\tabcolsep}{3pt}
\begin{tabular}{llrrrrrr}\toprule
Adoption & Case & GW & Sites & TWh & Water & Stressed & GHG\\\midrule
Linear & Low & 224.0 & 13,528 & 914 & 1,802 & 3,382 & 380 \\
Linear & Mid & 293.9 & 17,749 & 1,390 & 6,813 & 5,857 & 704 \\
Linear & Fast & 393.0 & 23,733 & 2,066 & 13,055 & 9,493 & 1,122 \\
Linear & Mitigation & 293.9 & 17,749 & 1,390 & 6,549 & 4,437 & 531 \\
Exponential & Low & 218.0 & 13,164 & 890 & 1,753 & 3,291 & 370 \\
Exponential & Mid & 286.0 & 17,272 & 1,353 & 6,629 & 5,700 & 685 \\
Exponential & Fast & 382.4 & 23,095 & 2,010 & 12,704 & 9,238 & 1,092 \\
Exponential & Mitigation & 286.0 & 17,272 & 1,353 & 6,372 & 4,318 & 517 \\
Logistic & Low & 256.8 & 15,509 & 1,048 & 2,065 & 3,877 & 436 \\
Logistic & Mid & 336.9 & 20,347 & 1,594 & 7,810 & 6,715 & 807 \\
Logistic & Fast & 450.5 & 27,208 & 2,368 & 14,966 & 10,883 & 1,286 \\
Logistic & Mitigation & 336.9 & 20,347 & 1,594 & 7,507 & 5,087 & 609 \\
\bottomrule\end{tabular}
\caption{Deterministic 2035 endpoints. GW is installed capacity; Sites are capacity-equivalent facility counts; TWh is facility electricity per year; Water is total water in billion L/yr; Stressed is the modeled number of water-stressed site equivalents; GHG is total emissions (operational plus embodied) in Mt CO$_2$e/yr.}\label{tab:results}\end{table}

\subsection{Electricity, water and emissions}
In every scenario, the electricity use increases. The Fast cases have both larger capacity and higher effective utilization. As a result, they need the most electricity and water. The Low cases have much smaller water footprints, as their demand and water intensity are lower. Under linear Mid, indirect water accounts for 4.52/4.90, or 92.2\% of the total modeled water. Cooling improvements alone cannot reduce the total footprint by much under this particular electricity-water assumption. In the Low scenarios, emissions also become flat towards the end of the period, as the cleaner grid offsets the growth. However, emissions in the Fast scenarios continue to rise. These greenhouse-gas estimates cover the whole sector and are expressed in CO$_2$e. They are neither AI-only nor CO$_2$-only estimates.

\subsection{Mitigation under matched demand}
For each adoption model, the Mid and Mitigation cases have exactly the same capacity, facility count and electricity trajectories. Mitigation cuts the direct water factor in half but leaves the indirect factor as it is. As a result, total water drops by only 3.88\%. The stressed-site endpoint falls by 24.24\% (from a share of 0.33 to 0.25). Together, the grid and embodied-emission measures lower annual GHG in 2035 by about 25\%. These are deterministic comparisons, so they only hold for the interventions specified here. Paired Monte Carlo reduction intervals are exported by the script but are not reported here.

\subsection{Uncertainty and sensitivity}
In the scenario figures, the simulation bands get wider, especially for facility counts, water and stressed-site equivalents. The inner bands show the 25th--75th percentiles, while the outer bands cover the 5th--95th. The dashed medians mostly follow the deterministic curves. These are pointwise intervals that depend on the model's conditions. They should not be read as simultaneous prediction bands or empirical confidence intervals. Exact quantiles and robustness comparisons are not reported in the main text.
\begin{figure}[htbp]\centering\makebox[\linewidth][c]{\includegraphics[width=1.20\linewidth]{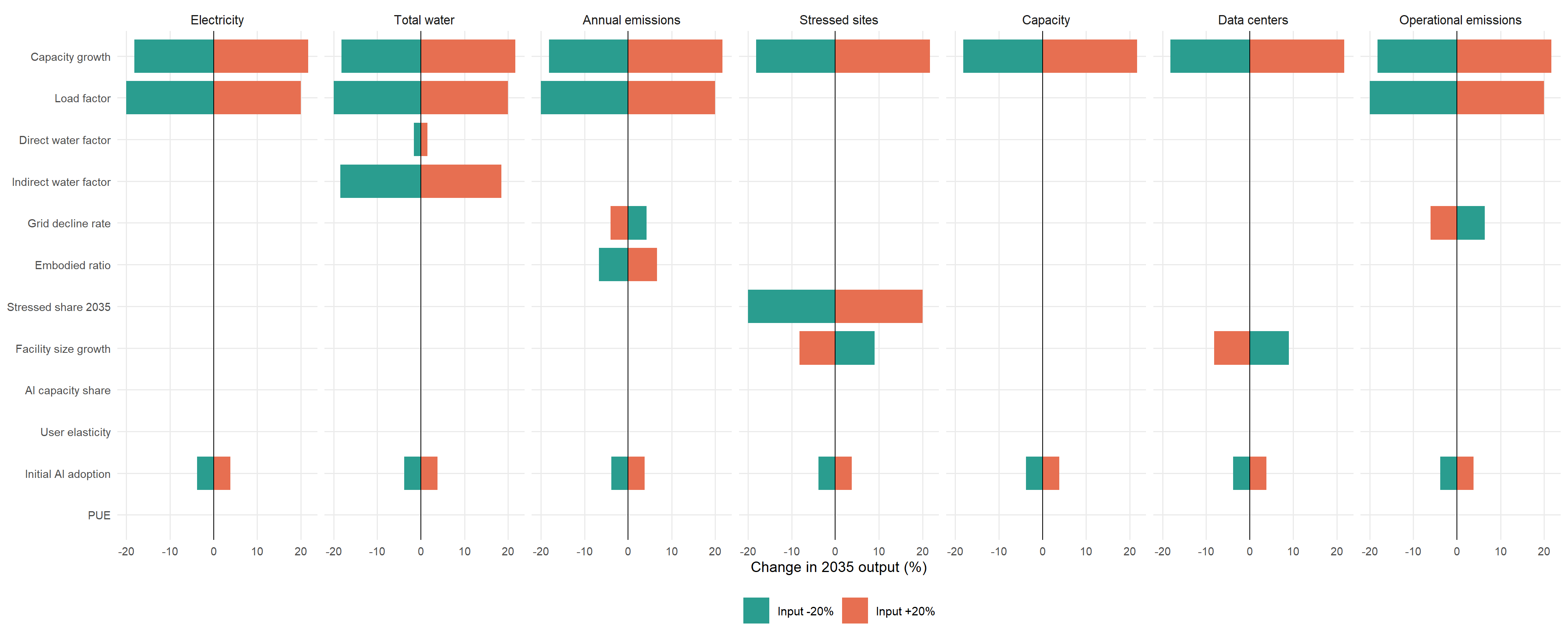}}\caption{One-at-a-time sensitivity of 2035 outputs to a 20\% decrease or increase in each input from the deterministic linear Mid baseline. The plot labels Data centers and Stressed sites denote capacity-equivalent facilities and water-stressed site equivalents, respectively. In the initial-adoption test, scenario adoption varies against the fixed linear reference user path.}\label{fig:sens}\end{figure}
Figure~\ref{fig:sens} shows that capacity growth and load factor have a strong influence on several outputs. For water, the indirect intensity is much more important than the direct one. For GHG, the results are affected by grid decarbonization and embodied ratio. For exposure counts, the stressed share and facility-size growth play the main role. When the capacity is fixed, larger facilities reduce the number of capacity-equivalent sites. Varying initial adoption changes scenario users relative to the fixed reference and therefore changes capacity. Varying AI share or elasticity alone at the deterministic linear Mid baseline leaves capacity unchanged because $U_t/U_t^*=1$ in those tests. For the displayed metrics, PUE also has no effect, since the facility capacity and facility-normalized water factors are fixed. It still changes the IT electricity. In the future, sensitivity analyses should include non-reference adoption paths, along with joint parameter variation.

\section{Discussion}
The results show how infrastructure growth, utilization, AI adoption and environmental intensity affect one another. The reference trajectory already includes the digital demand we expect. So the adoption adjustment only measures how far things move away from that path. The positive relationship is built into the model. It was not estimated from real-world observations. That means the model cannot tell us whether results are statistically significant or what caused them. The JLL capacity outlook and IEA electricity projection provide calibration benchmarks \cite{jll,iea2026}.

For the global water estimates, proxies based on US data are applied to electricity and cooling systems that differ widely. At the local level, water scarcity depends on the basin, season and water source, along with other users. Stressed-site equivalents also do not measure the farm losses or the number of affected people. The embodied-emission ratio is only a proxy, not a process-based lifecycle inventory. Several inputs also need independent calibration. These include the assumed working-age denominator and adoption anchor, capacity boundary and facility count. This also applies to elasticity and AI capacity share. The Low and Fast cases are scenarios defined by the authors, not official IEA forecasts. The 130 Gt CO$_2$ budget is kept only as a benchmark for context. Without CO$_2$-specific factors, the budget share and warming estimate are not reported.

\section{Limitations and Opportunities}

\subsection{Demand calibration and capacity measurement}
The adoption anchor, working-age share, AI capacity share and demand elasticity are assumed, and the reference trajectory already includes AI and cloud growth. The adjustment therefore shows deviations from that path, not the extra footprint caused by AI, which would require a defensible counterfactual. Workload-level reporting, facility metering, consistent capacity definitions (IT-rated or facility-rated) and historical backtests on years not used for calibration would improve the load factor and site estimates.

\subsection{Regional water and lifecycle accounting}
The global water totals apply US-derived factors to other regions, and the water savings under matched demand are small partly because the indirect factor is fixed. Linking facility cooling to monthly basin conditions, and electricity demand to regional generation and power-plant cooling \cite{siddik,lei,macknick,boulay}, would allow watershed-level assessment, including competing agricultural and household uses. The assumed shares of exposed sites provide a starting point for such siting scenarios. An inventory of construction, equipment manufacturing and replacement could replace the embodied-emission ratio, and CO$_2$-specific factors would allow the carbon budget to be related to cumulative CO$_2$ emissions.

\subsection{Uncertainty and mitigation design}
One-at-a-time sensitivity tests cannot show interactions, and AI share and elasticity drop out at the linear reference. A joint sensitivity analysis across adoption paths, scenarios linking heat, cooling load and grid conditions, and saved simulation draws with paired reduction outputs would address this. Because the mitigation measures are grouped, cooling, electricity sourcing, siting and embodied-carbon measures should also be tested separately and in combination, including hardware-efficiency and workload-shifting cases at constant delivered compute, and with costs, to compare mitigation portfolios.

\section{Conclusion}
The integrated scenario framework in this study suggests that the resource demand of data centers will increase substantially by 2035. This increase depends strongly on infrastructure growth and electricity supply. Under matched demand, mitigation reduces emissions and water-stress exposure more than the total water, based on the assumed indirect intensity. A broader set of mitigation measures is also needed. These measures should address water use in electricity generation, cooling, siting and equipment lifecycle emissions. In the future, observed data should be used to calibrate adoption and compute demand. Regional water and grid factors could also be included, along with a joint evaluation of uncertainties. It is important to note that these projections are conditional scenarios for the whole data-center sector. They are not causal estimates of AI impacts.

\section*{Declaration of competing interest}
The authors declare that they have no known competing financial interests or personal relationships that could have appeared to influence the work reported in this paper.

\section*{Funding}
This research did not receive any specific grant from funding agencies in the public, commercial, or not-for-profit sectors.

\section*{Declaration of generative AI and AI-assisted technologies in the writing process}
During the preparation of this work the authors used Claude (Anthropic) in order to assist with code development, LaTeX formatting and language editing. After using this tool, the authors reviewed and edited the content as needed and take full responsibility for the content of the publication.

\section*{Data availability}

The R script that generates all scenario outputs and the resulting data files are available from the authors upon reasonable request.

\providecommand{\doi}[1]{\href{https://doi.org/#1}{\nolinkurl{#1}}}
\bibliographystyle{unsrtnat}
\bibliography{ref}

\clearpage
\appendix
\setcounter{figure}{0}
\renewcommand{\thefigure}{A.\arabic{figure}}
\renewcommand{\theHfigure}{appendix.A.\arabic{figure}}
\section{Scenario trajectories}
\enlargethispage{1\baselineskip}
\begin{figure}[!ht]\centering\includegraphics[width=\linewidth]{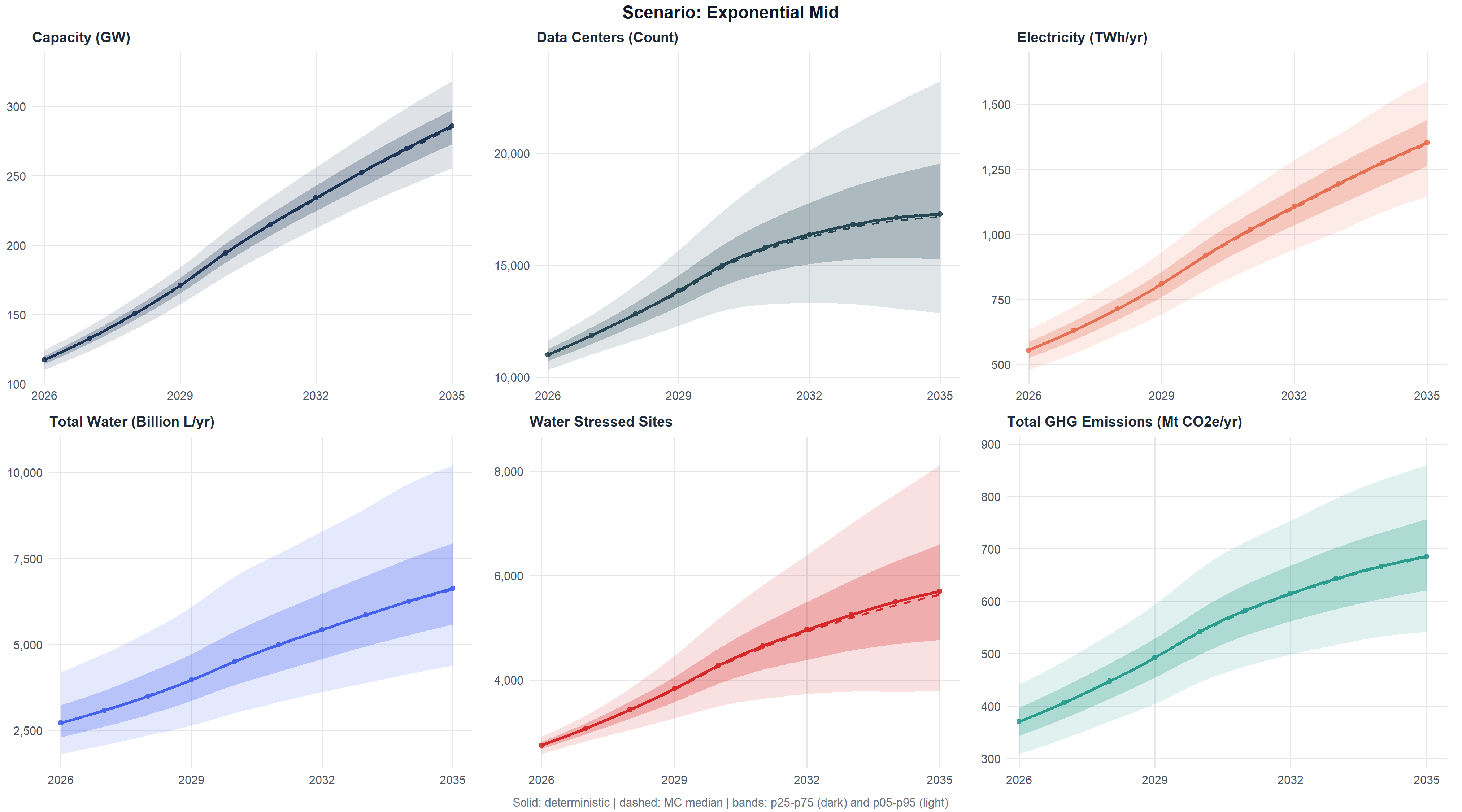}\caption{Exponential Mid scenario. Solid: deterministic; dashed: simulation median; bands: 25th--75th and 5th--95th percentiles.}\end{figure}
\begin{figure}[!ht]\centering\includegraphics[width=\linewidth]{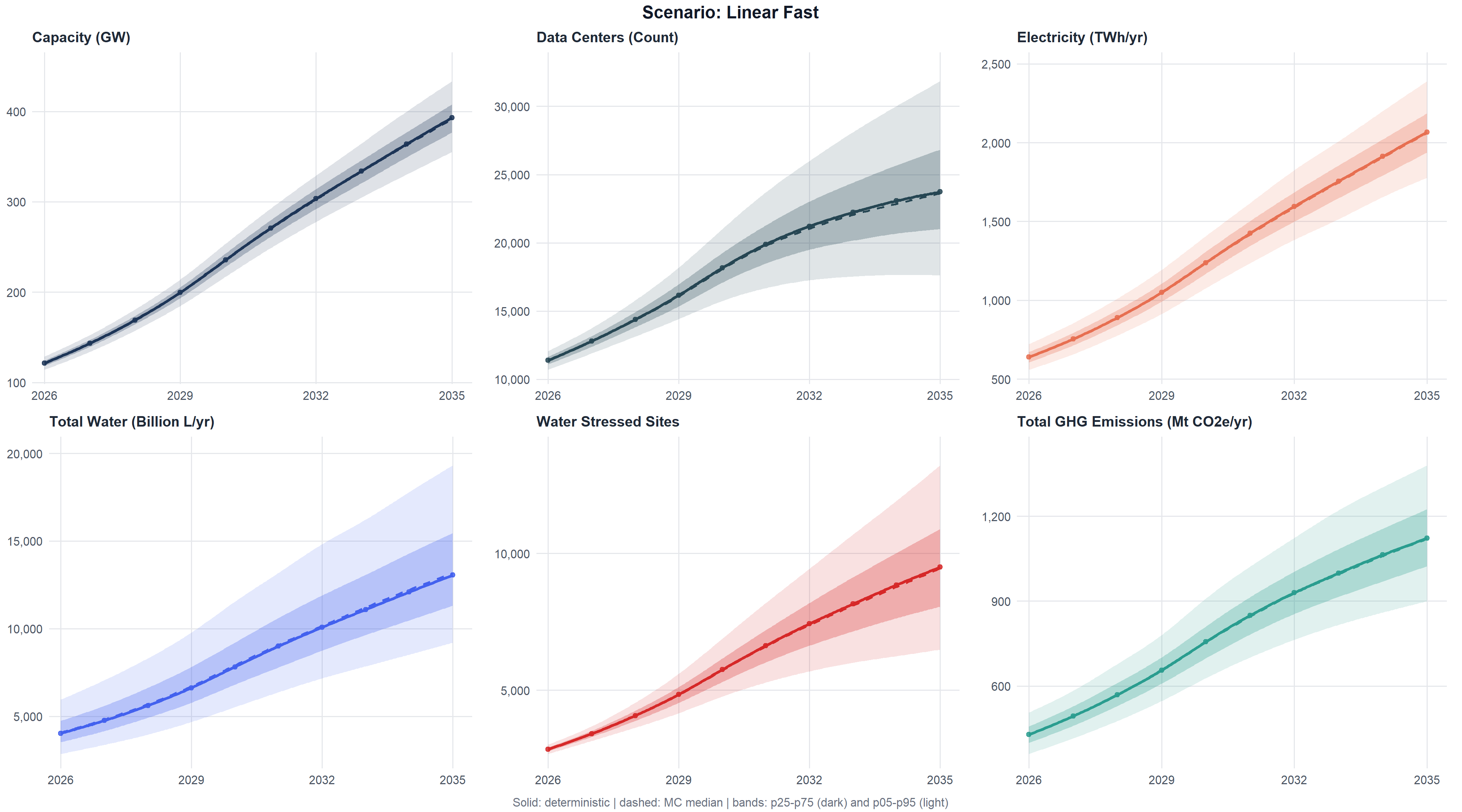}\caption{Linear Fast scenario. Solid: deterministic; dashed: simulation median; bands: 25th--75th and 5th--95th percentiles.}\end{figure}
\begin{figure}[p]\centering\includegraphics[width=\linewidth]{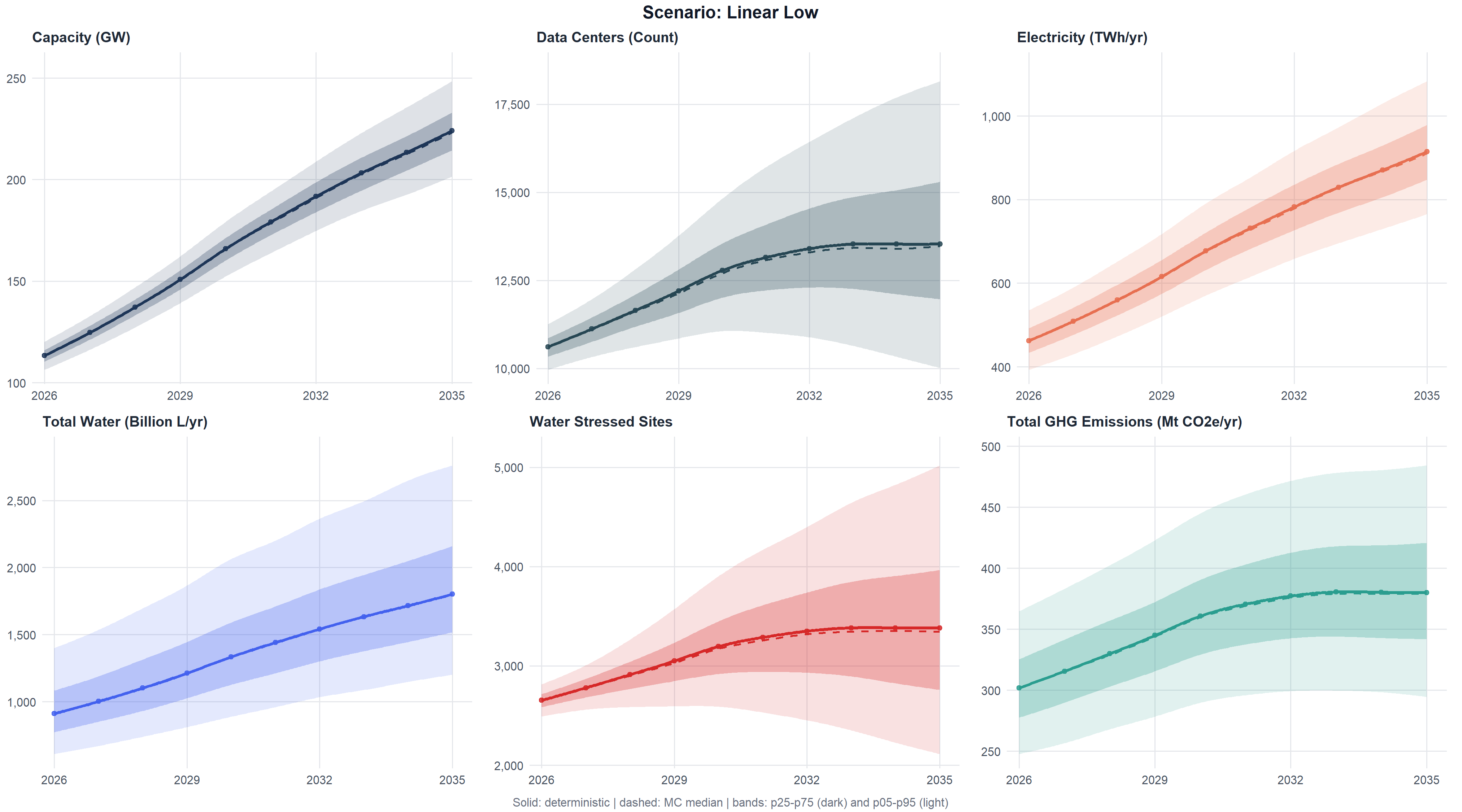}\caption{Linear Low scenario. Solid: deterministic; dashed: simulation median; bands: 25th--75th and 5th--95th percentiles.}\end{figure}
\begin{figure}[p]\centering\includegraphics[width=\linewidth]{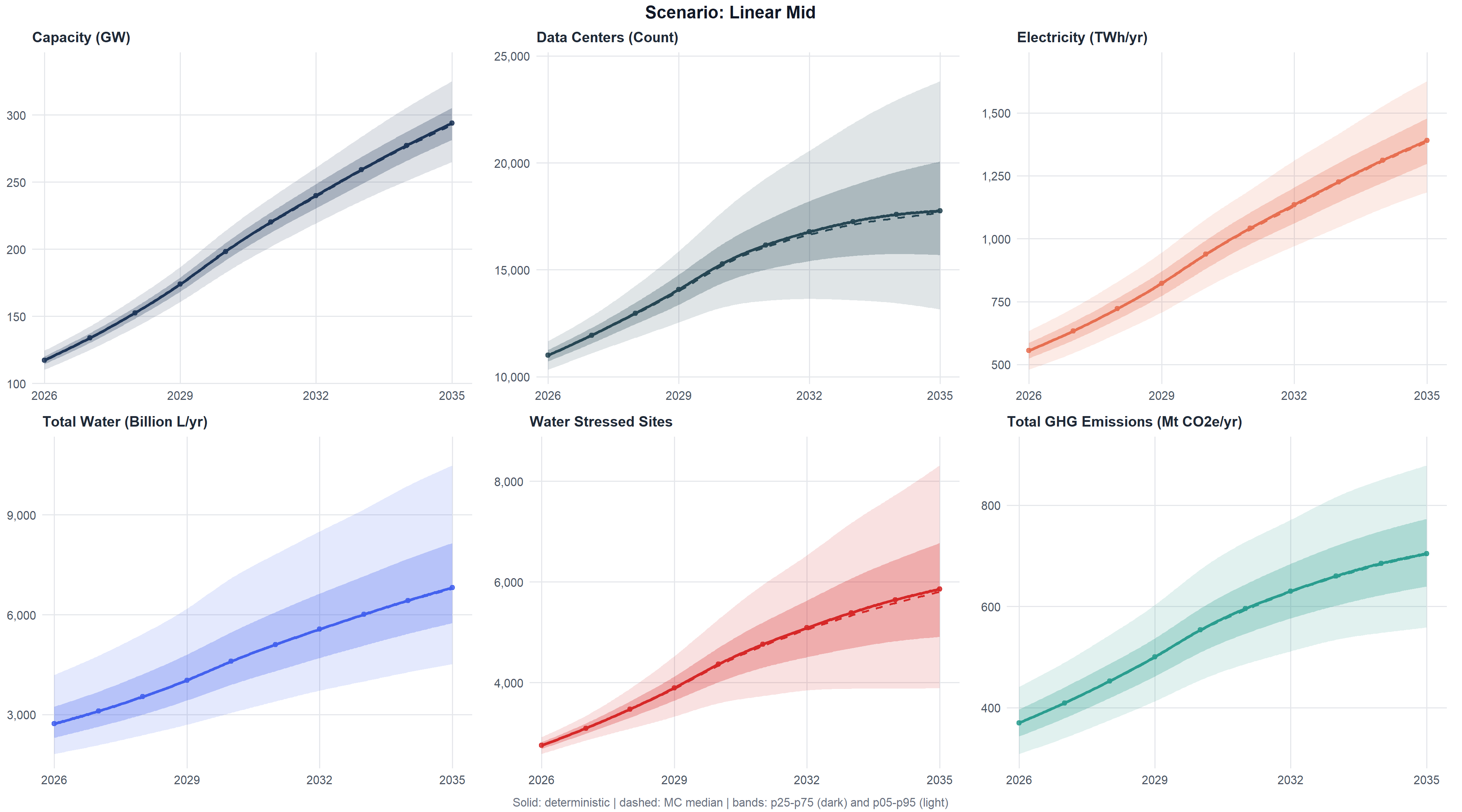}\caption{Linear Mid scenario. Solid: deterministic; dashed: simulation median; bands: 25th--75th and 5th--95th percentiles.}\end{figure}
\begin{figure}[p]\centering\includegraphics[width=\linewidth]{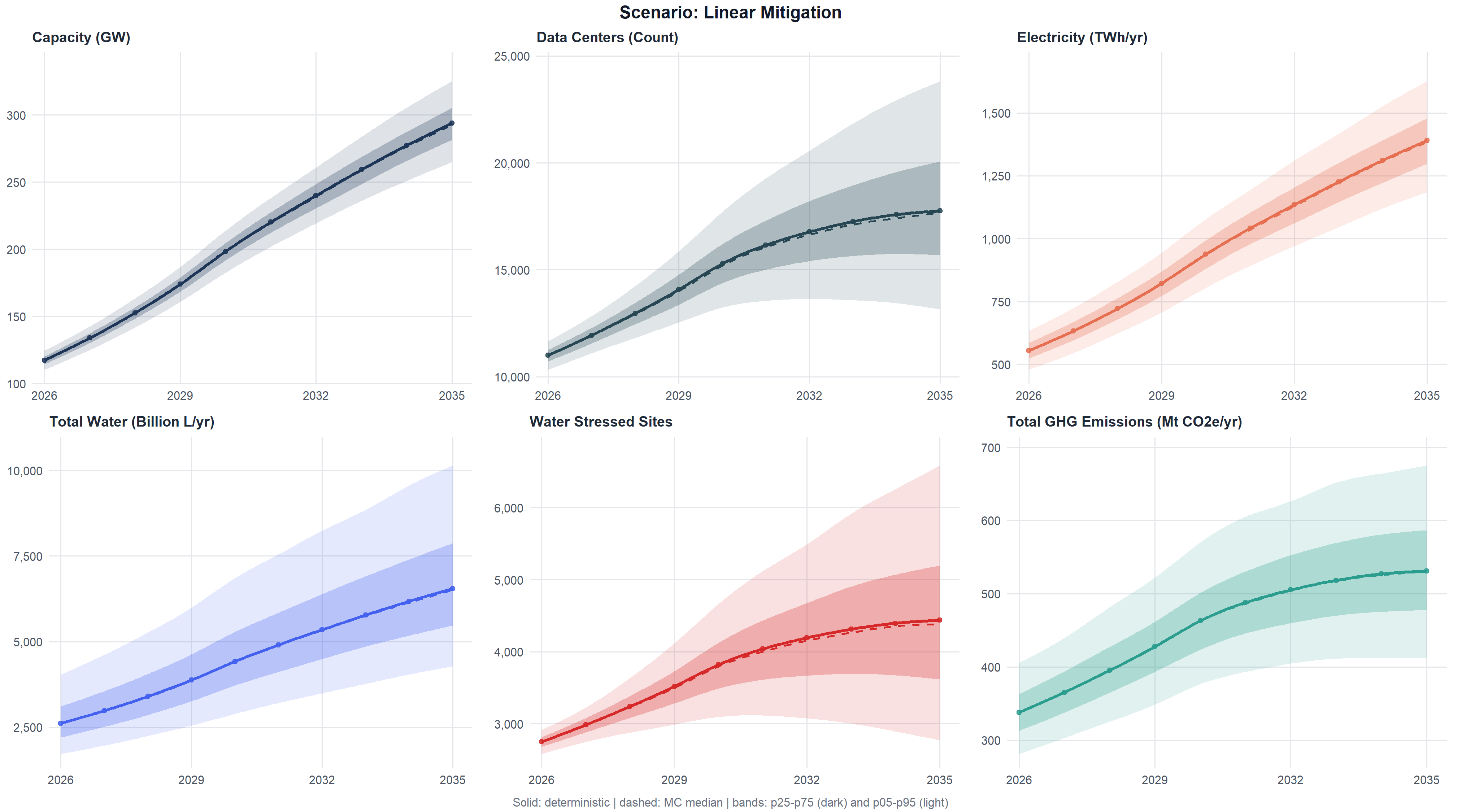}\caption{Linear Mitigation scenario. Solid: deterministic; dashed: simulation median; bands: 25th--75th and 5th--95th percentiles.}\end{figure}
\begin{figure}[p]\centering\includegraphics[width=\linewidth]{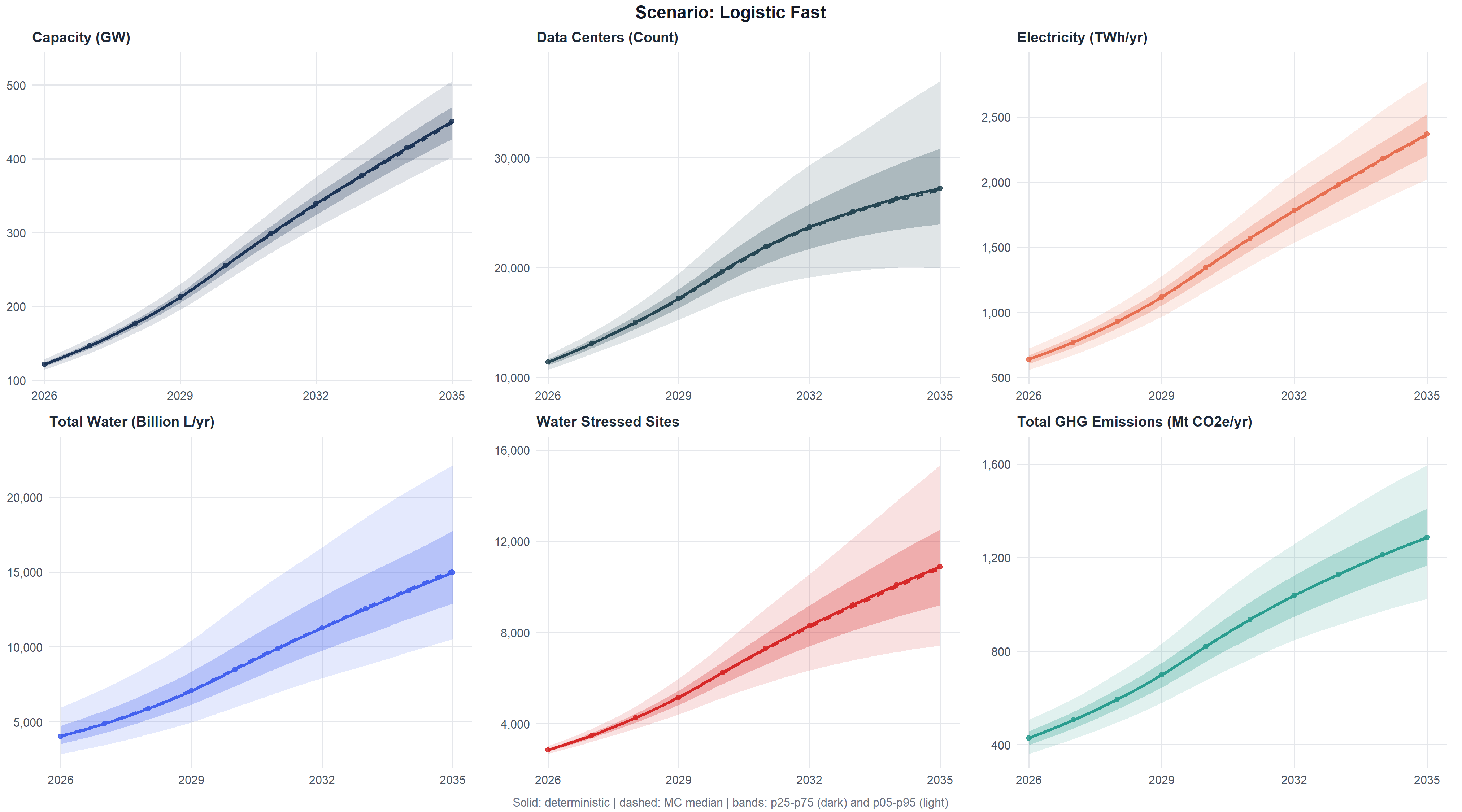}\caption{Logistic Fast scenario. Solid: deterministic; dashed: simulation median; bands: 25th--75th and 5th--95th percentiles.}\end{figure}
\begin{figure}[p]\centering\includegraphics[width=\linewidth]{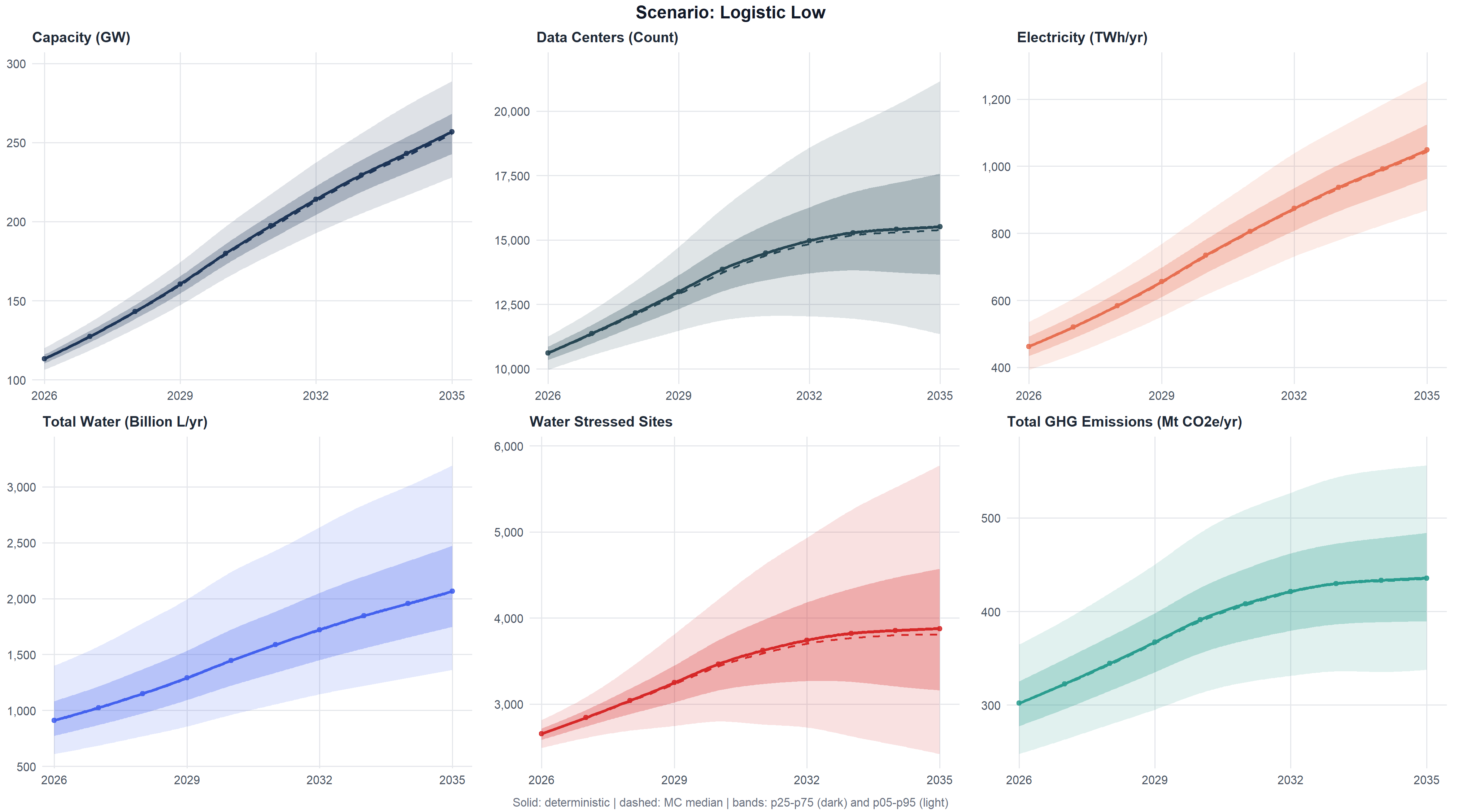}\caption{Logistic Low scenario. Solid: deterministic; dashed: simulation median; bands: 25th--75th and 5th--95th percentiles.}\end{figure}
\begin{figure}[p]\centering\includegraphics[width=\linewidth]{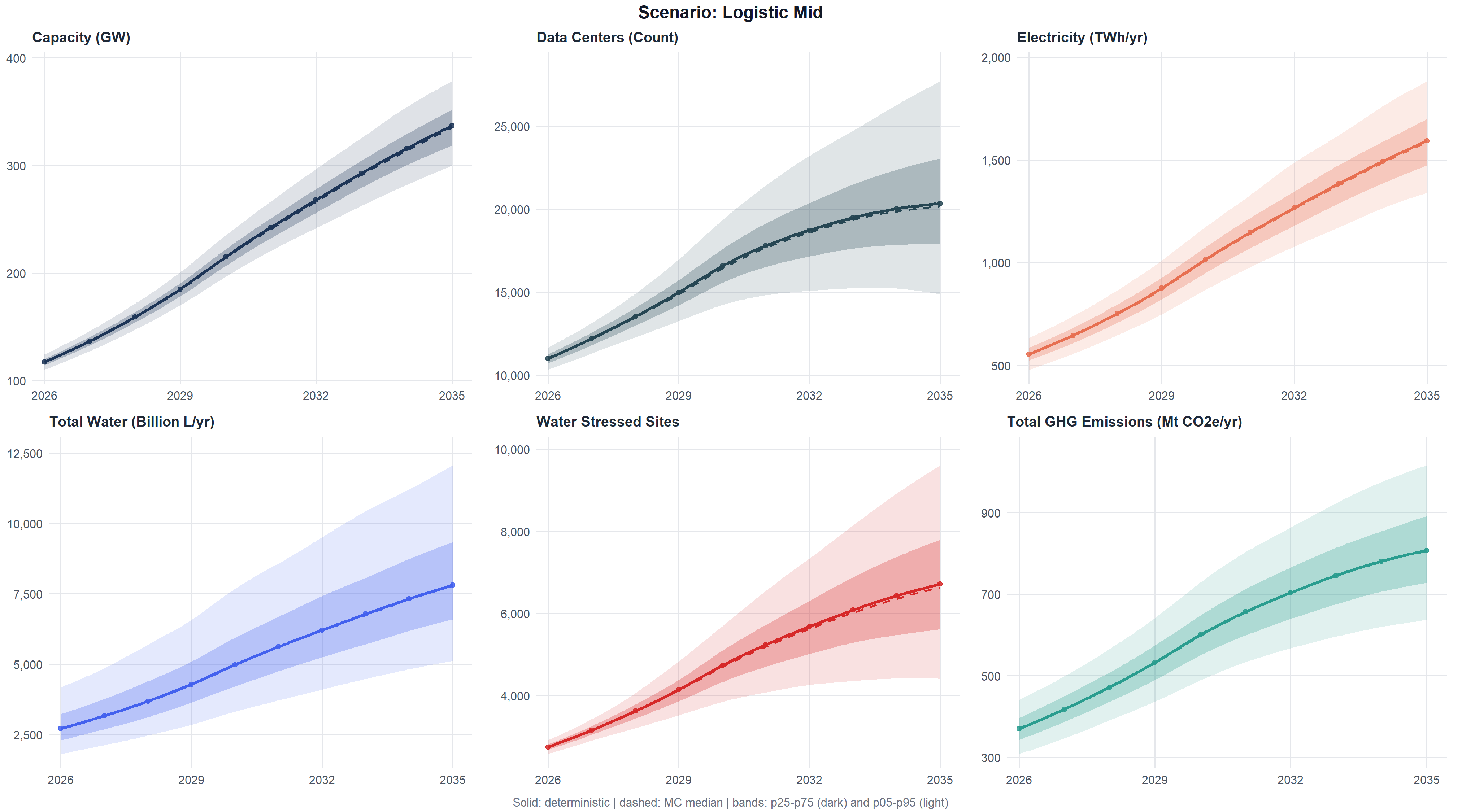}\caption{Logistic Mid scenario. Solid: deterministic; dashed: simulation median; bands: 25th--75th and 5th--95th percentiles.}\end{figure}
\begin{figure}[p]\centering\includegraphics[width=\linewidth]{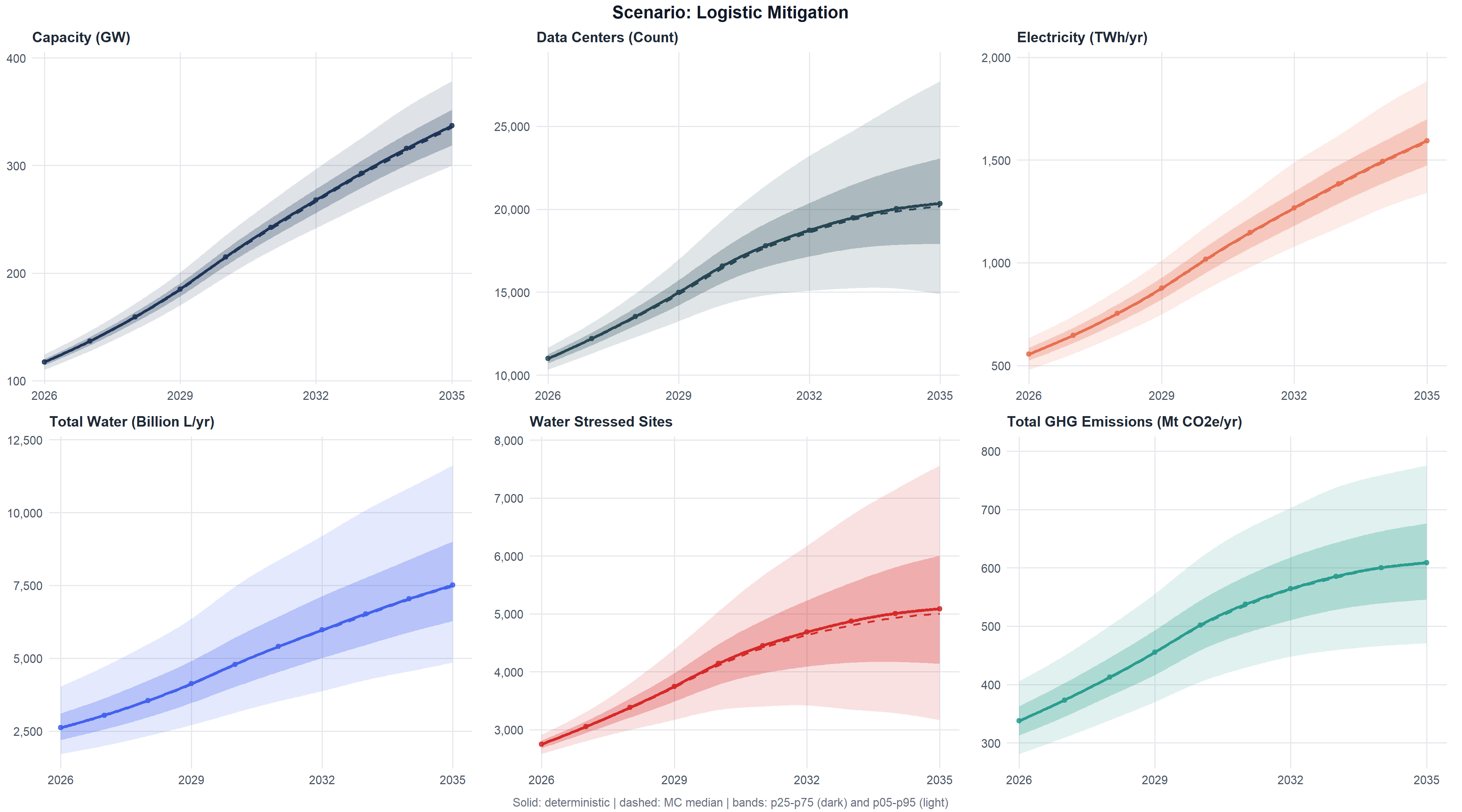}\caption{Logistic Mitigation scenario. Solid: deterministic; dashed: simulation median; bands: 25th--75th and 5th--95th percentiles.}\end{figure}
\clearpage\end{document}